\documentclass[sigconf, nonacm]{acmart}

\usepackage{pvldb}
\setcopyright{none}
\usepackage{subcaption} 
\renewcommand\vldbdoi{XX.XX/XXX.XX}
\renewcommand\vldbpages{XXX-XXX}
\renewcommand\vldbavailabilityurl{URL_TO_YOUR_ARTIFACTS} 

\providecommand{\stepr}[1]{\ding{\numexpr181+#1\relax}}
\providecommand{\stepw}[1]{\textcircled{\scriptsize #1}}

\usepackage{xcolor}

\usepackage{pifont}
\usepackage{algorithm}
\usepackage[noend]{algpseudocode}
\newcommand{\ubpool}{UB-Pool}
\newcommand{\branchmem}{BranchMem}
\begin{document}
\title{BranchMem: A Shared Page Pool for Efficient Reads in Branching Databases}


\author{Arsalan Khan}
\affiliation{%
  \institution{Huawei}
  \country{}
}
\email{arsalan.khan9@huawei.com}

\author{Hamid Alian}
\affiliation{%
  \institution{Huawei}
  \country{}
}
\email{hamid.alien@huawei.com}

\author{Denghong Liao}
\affiliation{%
  \institution{Huawei}
  \country{}
}
\email{liaodenghong@huawei.com}
\author{Yifei Qi}
\affiliation{%
  \institution{University of Waterloo}
  \country{}
}
\email{y7qi@uwaterloo.ca}

\author{Xi Chen}
\orcid{0000-0002-1825-0097}
\affiliation{%
  \institution{Huawei}
  \country{}
}
\email{xi.chen5@huawei.com}

\begin{abstract}
LLM agents increasingly explore alternative actions by forking database state, and disaggregated databases make such forks cheap by sharing unchanged pages across branches in storage. Reading a branch, however, remains expensive. Each branch runs on its own compute node with a cold buffer pool, so the storage layer reconstructs every inherited page version separately for each branch that reads it, even when sibling branches read the same versions. We present \ubpool{}, a shared page pool built on UnifiedBus (UB), Huawei's high-speed hardware interconnect that provides memory-semantic access to remote resources through load/store, asynchronous read/write, and atomic operations. The pool holds reconstructed page versions once and serves them to all compute nodes. The PageServer fills the pool, and compute nodes read from it directly over UB. \ubpool{} identifies each page version by the write that created it rather than by the branch that requests it. Branches that inherit the same version therefore find the same entry without coordination, and only the first request pays for reconstruction. We implement \ubpool{} in openGauss with a Neon-style disaggregated storage layer and evaluate it on \branchmem{}, a branching workload derived from agent-memory evolution. Without the pool, the PageServer reconstructs each page version 26 times on average across a 155-branch tree. \ubpool{} removes 93.8\% of PageServer fetches and reduces page transfer from 1.77\,GB to 112\,MB. It serves a hit in about 4\,$\mu$s instead of about 237\,$\mu$s for a fetch, and it shortens execution of the full tree by 24\% with 20{,}000 memories in the store.
\end{abstract}

\maketitle

\vldbtopmatter

\section{Introduction}
\label{sec:intro}

LLM agents increasingly explore alternative actions by generating and evaluating multiple candidate states~\cite{yao2023tot,zhou2024lats}. When these states involve persistent data, database branching provides a natural abstraction: an agent can fork a database state, modify each branch independently, and compare the outcomes without affecting other branches~\cite{liu2026overlords,ang2026branchbench}. Branching also supports what-if analysis~\cite{campbell2022whatif}, collaborative data management~\cite{bhardwaj2015datahub,huang2017orpheusdb}, and isolated development and testing~\cite{neon2026branching}. In all of these scenarios, branches must evolve independently while sharing the data that they have not changed.

Existing systems provide this sharing at different layers of the data stack, including block-level copy-on-write~\cite{tigerdata2026forks}, page-level versioning~\cite{sowell2012minuet,linnakangas_neon}, and content-addressed data structures~\cite{wang2018forkbase,dolt2026prolly}. These designs make different trade-offs in branch creation, data access, and support for comparison and merging~\cite{maddox2016decibel,ang2026branchbench}. Recent evaluations show that they still struggle as branches become numerous or deeply nested~\cite{ang2026branchbench}. A further cost appears when branches execute on different compute nodes. In a disaggregated architecture such as Neon's~\cite{linnakangas_neon}, branches share pages in the storage layer, but each compute node caches pages privately. Nodes that run related branches therefore fetch the same ancestor pages from storage repeatedly.

This redundancy is most pronounced when branches read a large shared history but update little of it. Evolving LLM agent memory is a natural example. Agents accumulate and revise long-term memories~\cite{packer2023memgpt,xu2025amem}, and alternative reasoning trajectories may evolve independently from a common memory state~\cite{wu2025gcc}. Existing benchmarks do not capture this combination. Memory benchmarks, such as LoCoMo~\cite{maharana2024locomo}, LongMemEval~\cite{wu2025longmemeval}, and MemoryAgentBench~\cite{hu2026memoryagentbench}, evaluate memory quality and retrieval rather than the page accesses and data-management costs that branching memory states induce. Branching benchmarks, such as BranchBench~\cite{ang2026branchbench} and BranchBenchV2~\cite{ang2026branchbenchv2}, measure these costs for general agentic workflows, but do not model long-term memories that evolve through a branch hierarchy.

To fill this gap, we introduce \branchmem{}, a branching workload derived from multi-session conversational histories and A-Mem-style memory evolution~\cite{xu2025amem}. It models a hierarchy of branches that inherit historical memories from their parents while independently updating their own states. \branchmem{} thereby exposes how much data related branches share, and how often they access it, as the hierarchy grows.

To exploit this sharing across compute nodes, we present \ubpool{}, a shared page pool built on UnifiedBus (UB), Huawei's high-speed interconnect~\cite{liao2025ubmesh,zuo2025cloudmatrix}. Like CXL~\cite{dassharma2024cxl}, UB lets processors access remote memory with load and store instructions, so a page fetched by one compute node can be reused by others without another request to storage. Prior shared page pools serve compute nodes that operate on a single database state~\cite{li2024gaussdb,yang2025polarcxlmem}, whereas \ubpool{} shares ancestor pages among nodes that run different branches.

In summary, this paper makes the following contributions:




\begingroup
\setlength{\leftmargini}{1.4em}
\begin{itemize}
    \item \textbf{The \branchmem{} dataset and branching workflow.}
    We introduce a dataset of 3{,}905 branching sessions and 11{,}715 questions derived from LoCoMo, together with a reproducible workflow that combines BranchBench's branch lifecycle with A-Mem-style memory evolution through SQL and vector search.

    \item \textbf{A characterization of cross-branch page reuse.}
    We show that private caches absorb re-reads within a branch but not across branches, and measure how the remaining redundancy changes with buffer size, memory-store growth, retrieval breadth, and index type. In our experiments, the PageServer reconstructs each requested page version 26.3 times on average, and 96.2\% of its requests repeat a version it has already reconstructed.

    \item \textbf{Cross-compute page sharing with \ubpool{}.}
    We design and implement \ubpool{} for openGauss--Neon, using write-derived version identities and safe fallback to share reconstructed pages across compute nodes. It removes 93.8\% of PageServer fetches, reduces page transfer from 1.77\,GB to 112\,MB, and shortens the walk of the whole tree by 12\%, rising to 24\% with 20{,}000 memories.
\end{itemize}
\endgroup

\section{Benchmarking Memory under Agentic Branching}
\label{sec:branchmem}

\subsection{A New Dataset for Agentic Branching}
\label{sec:dataset}

\begin{figure}[t]
  \centering
  \includegraphics[width=\columnwidth]{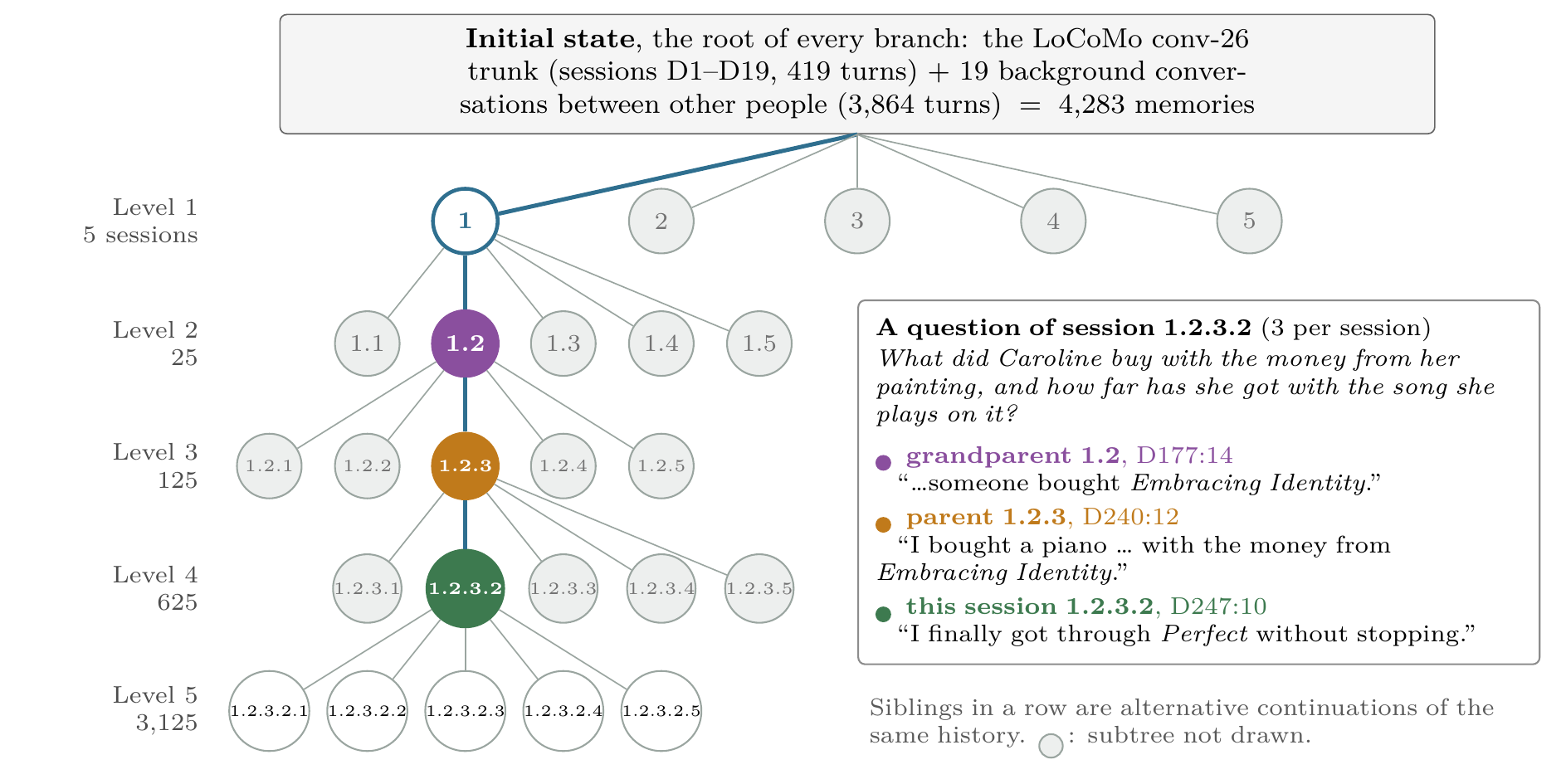}
  \caption{The session tree and its evidence rule.}
  \label{fig:tree}
\end{figure}

We introduce \branchmem{}, a dataset for evaluating memory under agentic branching, where an agent's conversation can split into several alternative continuations. Existing long-term memory benchmarks such as LoCoMo~\cite{maharana2024locomo} are linear: each conversation follows one timeline, and every question is asked against that single history. Agentic branching needs alternative futures that share a past, so that a branch's questions can only be answered from its own lineage. LoCoMo's sessions cannot be rearranged into such a tree, because they form one sequence rather than alternatives to each other. We therefore keep a LoCoMo conversation as the shared trunk and generate the alternative continuations on top of it. \branchmem is organized as a tree (Figure~\ref{fig:tree}): each node is a conversation session, and each child continues its parent's conversation with new information. Sibling nodes share the same parent history but differ from one another, so each node is an alternative continuation of its parent.

For evaluation and reward, each node has questions whose evidence comes from three levels: the node itself, its parent, and its grandparent (Figure~\ref{fig:tree}, right; a first-level node has no grandparent, so two turns come from the node and one from the trunk). To answer correctly, a system has to retrieve context from earlier in the branch, not only from the current session. Because siblings share a past but not a future, the same storyline resolves differently in each branch, and only the branch's own lineage holds the right answer.

Before the root (trunk) node, the system ingests 19 background conversations, so it starts from a realistic memory state: 4,283 memories before any branching begins, where each memory is one dialogue turn. In total, the tree has \textbf{3,905} nodes, depth \textbf{5}, and \textbf{11,715} questions.

\begin{figure*}[t]
  \centering
  \includegraphics[width=\textwidth]{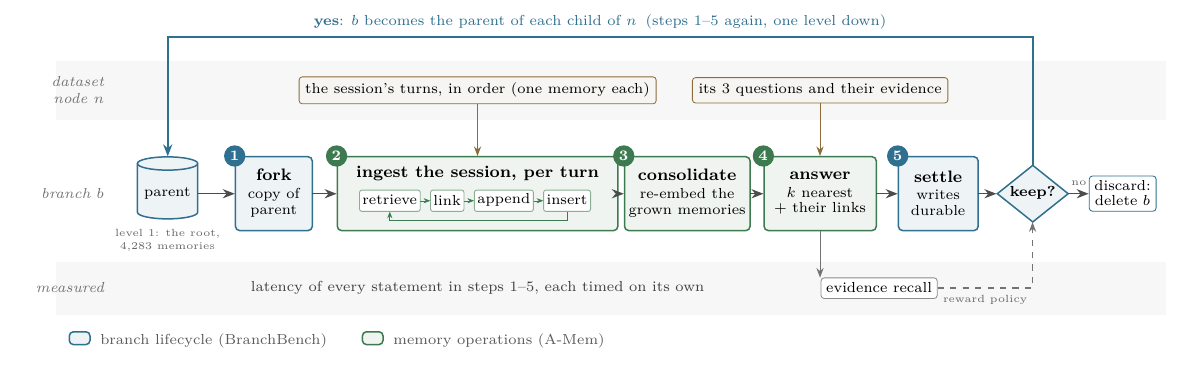}
  \caption{The per-branch workflow: BranchBench's branch lifecycle around A-Mem's memory operations.}
  \label{fig:workflow}
\end{figure*}

\subsection{A Branching Workflow for Benchmarking Branchable Databases}
\label{sec:workflow}

We introduce BranchMem, a benchmark workflow that works with any database that supports branching and accepts raw queries with vector search, for example Neon with a vector store. For each node in the dataset tree, the workflow creates a database branch and uses queries to build and extend a vector store holding that agent's memories.

The workflow combines two existing designs. Its branching lifecycle follows BranchBench~\cite{ang2026branchbench}: create a branch, act on it, then keep or discard it. BranchBench fills the act step with synthetic writes; we fill it with the memory operations of A-Mem~\cite{xu2025amem}, so each branch does what a real agent's memory system would do.

The workflow has two stages: \emph{startup} builds the initial memory system by ingesting the background conversations and the root conversation, and the \emph{per-branch workflow} runs once for each node in the dataset tree and consists of the five steps below (Figure~\ref{fig:workflow}).

\begingroup
\setlength{\leftmargini}{1.4em}
\begin{enumerate}
  \item \textbf{Fork} (BranchBench). The new branch starts as an exact copy of its parent's memory, including everything the parent itself wrote. It is then made readable and writable.

  \item \textbf{Ingest the session} (A-Mem; repeated for every conversation turn). Each turn goes through four steps:
  \begin{itemize}
    \item \emph{Retrieve:} find the memories closest to the new turn. These become the turn's neighbours for the next two steps.
    \item \emph{Strengthen:} record links from the new turn to those neighbours. This turns memory into a graph rather than a flat list, and the question-answering step later follows these links.
    \item \emph{Update neighbours:} append the new turn's text to each neighbour's stored context. The neighbour's vector is deliberately left stale until consolidation, which avoids re-embedding after every turn.
    \item \emph{Insert:} store the turn itself, keyed by its dialogue ID.
  \end{itemize}
  During ingestion, memories are never deleted; existing text is only extended.

  \item \textbf{Consolidate} (A-Mem; once, at the end of the session). Collect every memory whose text grew during the session and re-embed it, so the appended text finally reaches its vector. Until this step runs, those memories can only be found by their old meaning. The vector index is not rebuilt: the database adds each new vector to the index as it is written.

  \item \textbf{Answer questions} (A-Mem; repeated for every question). Each session has exactly three questions. For each question, retrieve the $k$ nearest memories by vector search, where $k$ is set in the benchmark configuration; the database decides whether to answer it exactly or through its approximate nearest neighbour (ANN) index. Then add the memories each hit is directly linked to (one hop). Results are returned with the best hit first, each followed by its links. Retrieval is scored by evidence recall: the fraction of the question's gold evidence turns that appear in the retrieved memories.

  \item \textbf{Settle and decide} (BranchBench). First, the branch settles: its writes are made durable in storage before any child forks from it. Then the workflow decides whether the branch survives and forks children, or is discarded. The share of branches that survive is set in the configuration, and survivors are chosen either at random or by evidence recall.
\end{enumerate}
\endgroup

\paragraph{Relation to A-Mem.}
Steps 2--4 inherit A-Mem's memory operations and adapt them to a database setting. A-Mem adds a note by retrieving its nearest neighbours, linking the note to them (``strengthen''), updating the neighbours (``update neighbour''), and storing the note; it answers a query with its hits followed by their linked notes. We keep these operations and their order, and express each as database queries (Table~\ref{tab:amem}): links become rows in an edge table, neighbour updates become in-place updates of stored memories, and A-Mem's periodic consolidation becomes a re-embedding of the grown memories at the end of each session. Where A-Mem lets an LLM decide case by case whether and how to evolve memory, we apply a fixed rule, so every branch issues the same reproducible sequence of reads and writes and the measurements reflect the database.

\begin{table*}[t]
  \centering
  \caption{A-Mem's memory operations, their BranchMem counterparts, and the SQL that BranchMem issues.}
  \includegraphics[width=\textwidth]{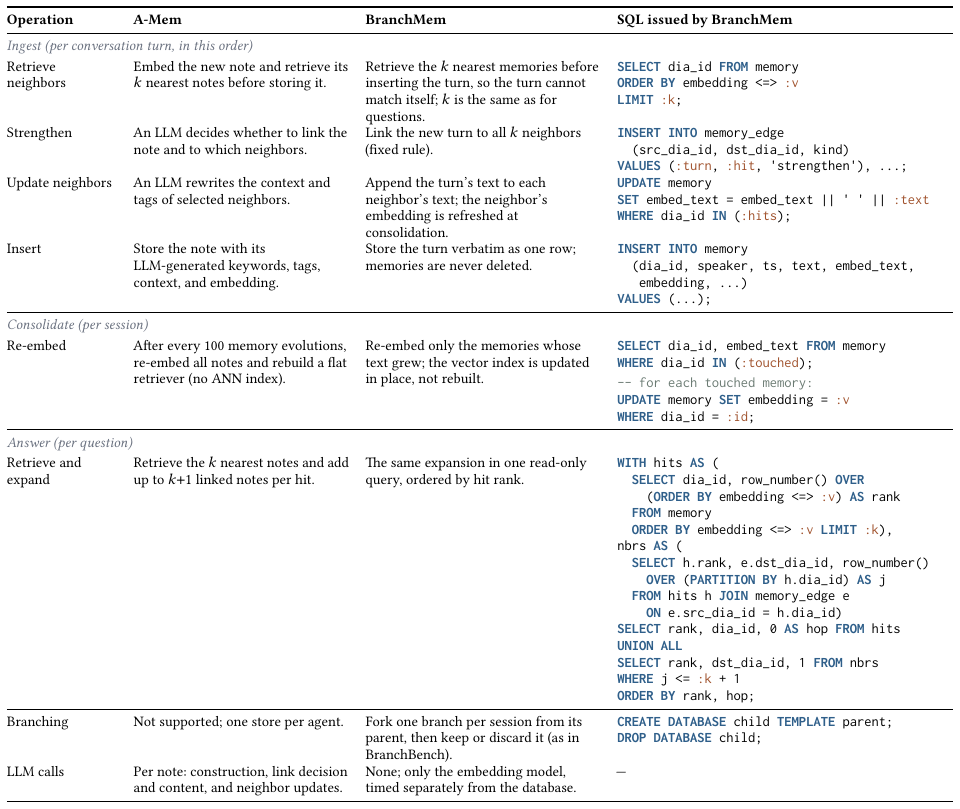}
  \label{tab:amem}
\end{table*}

\section{Shared Page Pool for Branchable Databases}
\label{section:ub_design}

\begin{figure*}[t]
 \centering
 \includegraphics[width=\textwidth]{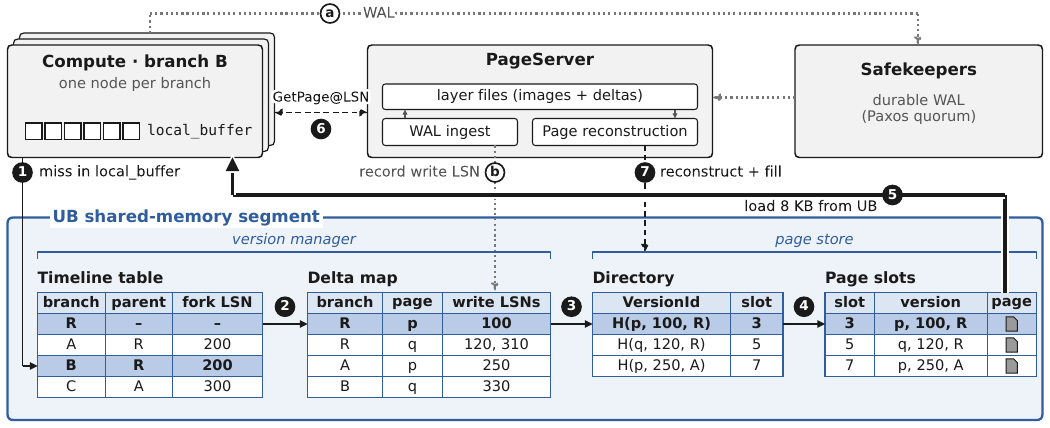}
 \caption{\ubpool{} overview. Compute nodes (one per branch) and the PageServer map one UB shared-memory segment holding the version manager and the page store. Solid: hit path; dashed: miss path; dotted: write path. Branch $B$ reads page $p$, which it inherits from root $R$ \stepr{1}--\stepr{2}, and finds version $H(p,100,R)$ in slot~3 \stepr{3}--\stepr{5}; on a miss the PageServer reconstructs and fills the slot \stepr{6}--\stepr{7}. Ingest records page writes in the delta map \stepw{a}--\stepw{b}.}
 \label{fig:system_overview}
\end{figure*}

This section presents \ubpool{}, a shared page pool in UnifiedBus (UB) memory for branched openGauss--Neon databases. We first explain why the baseline repeatedly reconstructs the same pages and why a shared pool removes this work, then give an overview of the design (\S\ref{section:ub_design:arch}). Next, we describe how page versions are named (\S\ref{section:ub_design:version}) and how a read is resolved to a page version (\S\ref{section:ub_design:manager}). Finally, we present the layout of the shared-memory segment, its concurrency control, and its eviction policy (\S\ref{section:ub_design:shared-memory}).

\paragraph{Neon architecture.} Neon~\cite{neon} splits a PostgreSQL-compatible database into stateless \emph{compute nodes} and a shared storage service. Our system keeps Neon's storage tier and replaces the PostgreSQL engine with openGauss. Each compute node is an openGauss instance that serves a single branch and has no durable local storage. It streams its write-ahead log (WAL) to a quorum of \emph{safekeepers}, which make it durable, and it obtains every page it does not cache locally from the \emph{PageServer} through a \textsc{GetPage@LSN} request. The PageServer stores ingested WAL as immutable layer files of page images and WAL deltas. It answers a request by \emph{reconstructing} the page, starting from the newest image at or below the requested log sequence number (LSN) and replaying the newer deltas up to that LSN.

\paragraph{Branching.} A branch is a Neon \emph{timeline}. Creating a branch copies no data. It only records the parent timeline and the fork LSN, and a read below the fork point falls through to the parent's layers. Branch creation is therefore cheap, about 3.9\,ms in our setup (\S\ref{section:eval:perf}). Starting a compute node for the new branch takes far longer, about 1.8\,s.

Branching makes storage cheap but leaves reads expensive. We identify two sources of repeated work:
\begingroup
\setlength{\leftmargini}{1.4em}
\begin{enumerate}
  \item \textbf{Redundant page reconstruction.} Branches share the \emph{stored} database but not its reconstructed pages, for two reasons. First, compute-side caches are private and short-lived. Each branch runs on a fresh compute node, whose buffer pool (\emph{local\_buffer} in Figure~\ref{fig:system_overview}) and local file cache (LFC) start empty and are discarded when the branch is closed. Second, the PageServer caches blocks of layer files, not reconstructed pages. When $N$ siblings read the same inherited page, the PageServer thus reconstructs it $N$ times. Siblings overlap heavily. They fork from the same parent at the same LSN, every search enters the vector index through the same entry point and upper layers, and the post-session row count scans the whole table. Reconstruction work therefore grows with the number of branches, while the distinct data read does not (\S\ref{section:eval:sharing}).
 
 \item \textbf{Repeated reads within a branch.} A compute node's local buffer is sized for one branch and typically cannot hold the branch's working set, since many branches might run on the same host and each node is given little memory. The buffer therefore evicts pages that the branch later reads again, although they have not changed. Neon serves these re-reads from the LFC, a larger cache below the buffer pool that keeps the pages the node has fetched or written in a local file. Only a page that the LFC no longer holds goes back to the PageServer, which reconstructs it once more. The number of re-reads grows as the buffer pool shrinks or the memory store grows, and in our measurements the LFC can absorb much of it (\S\ref{section:eval:sens}).

\end{enumerate}
\endgroup

\paragraph{Why a shared pool.} Being private to its compute node, the LFC removes repetition within a branch but not across branches. A read that repeats another branch's read asks for a page version that the PageServer has already reconstructed. Serving it without the PageServer requires a cache of reconstructed pages that every compute node can read. Larger private caches would not help. Even if each compute node kept its working set, five sibling buffer pools would hold about 12{,}500 copies of 3{,}055 distinct versions, roughly 98\,MB for 24\,MB of data, and each copy would still be reconstructed separately. A cache inside the PageServer would avoid the repeated reconstruction but not the request, since every hit would still cost a round trip to the PageServer. A pool in UB shared memory avoids both costs. It keeps one copy of each version, which a compute node reads with a memory copy, without contacting the PageServer. The pool is probed before the LFC, so it also serves a node's own re-reads, at about the cost of an LFC hit (\S\ref{section:eval:perf}).

\subsection{Design Overview}
\label{section:ub_design:arch}

\paragraph{Architecture.} \ubpool{} adds one tier between the compute nodes' buffer pools and the PageServer. It is a pool of reconstructed page versions in a single UB shared-memory segment that the PageServer and every compute node map (Figure~\ref{fig:system_overview}). The segment has two components. The \emph{version manager}, a timeline table and a delta map, records the branch tree and the LSNs at which each page was written. The \emph{page store}, a directory and the page slots, holds reconstructed page versions.

\paragraph{Write path.} The write path gains a single step. The compute node streams its WAL to the safekeepers. While ingesting it \stepw{a}, the PageServer records the LSN of every page write in the delta map \stepw{b} without reconstructing any page.

\paragraph{Read path.} The read path gains a pool lookup. When a page misses a compute node's buffer pool, the node walks the version manager to determine which version of the page its branch should see \stepr{1}, maps that version to a slot through the directory, and copies the page directly from UB memory \stepr{5}. If the walk cannot name a version, or the version is not in the pool, the read continues as in the baseline, to the LFC and then through \textsc{GetPage@LSN} to the PageServer \stepr{6}, which reconstructs the page and fills a slot before replying. A version is named by the write that created it, not by the branch that requests it. Siblings that inherit a version therefore resolve to the same slot without coordinating, and only the first of them pays for its reconstruction while the version remains in the pool.

\paragraph{Design principles.}
\label{section:ub_design:principles}
Three principles let processes share the segment without locks or a coherence protocol:
\begingroup
\setlength{\leftmargini}{1.4em}
\begin{itemize}
 \item \textbf{(P1) Immutable page versions.} A slot holds a page as of one write operation. A later write creates a new version in a different slot instead of updating the old one. A slot thus stays correct for every branch that can see it, and no explicit invalidation is needed.
 \item \textbf{(P2) A single writer.} Only the PageServer process writes page data and version metadata. Compute nodes copy pages out and update only a last-read timestamp used for replacement, so the segment needs no additional locking.
 \item \textbf{(P3) Safe fallback.} A lookup returns either a version or \emph{unknown}, in which case the reader falls back to the PageServer. Any incomplete state therefore costs a miss, never a wrong version of the page.
\end{itemize}
\endgroup

\subsection{Version Identity}
\label{section:ub_design:version}

Sharing requires a key that is identical for every branch that sees the same page version, and the \textsc{GetPage@LSN} request does not provide one. A primary compute node requests the latest version by setting the request LSN to the maximum value, which the PageServer maps to the branch's current position, the \emph{effective} LSN. Each branch has its own WAL, so two branches reading the same unchanged page present different effective LSNs, and a key containing that LSN rarely matches across branches.

\ubpool{} instead identifies a page version by the write that created it:
\begin{equation}
 \mathit{VersionId} = H\big(\mathit{pagekey},\ \mathit{lsn}_v,\ \mathit{tl}_o\big),
 \label{eq:versionid}
\end{equation}
where $\mathit{pagekey}$ is the PageServer's 128-bit encoding of $\langle$tablespace, database, relation, fork, block$\rangle$, $\mathit{lsn}_v$ is the LSN of the newest write to the page that is visible to the reader (the \emph{version LSN}), $\mathit{tl}_o$ is the timeline that made that write (the \emph{owner}), and $H$ is a 128-bit hash.

Branches that resolve a page to the same owner and version LSN thus compute the same identity and find the same slot. The owner is needed because an LSN alone does not identify a write. After a fork, the parent and the child each extend their own WAL from the fork LSN, so both can write the same page at the same LSN with different contents. Each slot stores the full key beside the hash, so a hash collision costs a miss rather than a wrong page (\S\ref{section:ub_design:shared-memory}).

\paragraph{Lookup cut-off.} Resolution needs an upper bound on the version LSN, the \emph{cut-off}. The compute node uses the page's \emph{not-modified-since} LSN (an upper bound on the LSN of the page's last write that this compute node knows of), which Neon's storage manager already tracks per page. The PageServer uses the request's effective LSN. Every write to the page that the reader can see lies at or below the page's not-modified-since LSN, so for a primary compute node both cut-offs resolve to the same version, and hence to the same slot.

\subsection{Version Resolution}
\label{section:ub_design:manager}

Equation~\eqref{eq:versionid} requires $\mathit{lsn}_v$ and $\mathit{tl}_o$, which depend on which ancestors wrote the page and when. \ubpool{} keeps this information in the shared segment, in the version manager's two tables. Keeping it in UB memory lets a compute node resolve a version by itself, without asking the PageServer. A hit therefore needs no network message at all.

\paragraph{Timeline table.} The timeline table has one entry per branch. It records the branch's identifier, its parent's identifier and table index, the fork LSN, a completeness window (the LSN range over which every write of the timeline has been recorded), and a lower bound on the fork LSNs of its live children. Creating a branch adds one entry and touches no page, so \ubpool{} keeps branch creation $O(1)$.

\paragraph{Delta map.} The delta map has one row per (timeline, page) that the timeline has written. A read needs the newest write at or below its cut-off, which for a child's reads is its fork point. A fixed-size row therefore keeps a \emph{ring} with the LSNs of the page's few most recent writes, plus one \emph{pinned} older write that a live child still needs. A read below what the row covers returns unknown. The PageServer updates the delta map during WAL ingest. Every write to a relation page appends its LSN to the writing timeline's row, and once a batch is durable, the timeline's completeness window advances to the batch's LSN. Truncating or dropping a relation invalidates its rows. Ingest records metadata only and never materializes pages, so writes generate no pool traffic.

\begin{algorithm}[t]
\caption{Resolving a read to a page version}
\label{alg:resolve}
\small
\begin{algorithmic}[1]
\Require timeline $t$, page key $k$, cut-off LSN $c$
\Ensure a $\mathit{VersionId}$, or \textsc{Unknown}
\State $i \gets \textsc{FindTimeline}(t)$;\ $w \gets t$
\Loop
 \If{$i{=}\bot$} \State \Return \textsc{Unknown} \EndIf
 \State $e \gets \mathit{TL}[i]$ \Comment{\stepr{1} timeline entry}
 \If{$e.\mathit{state}{\neq}\textsc{Live}$ \textbf{or} $e.\mathit{id}{\neq}w$}
 \State \Return \textsc{Unknown} \Comment{recycled}
 \EndIf
 \If{$c > e.\mathit{ct}$} \State \Return \textsc{Unknown} \Comment{pending} \EndIf
 \If{$e.\mathit{fork} \le c < e.\mathit{vf}$} \State \Return \textsc{Unknown} \Comment{pruned} \EndIf
 \State $r \gets \textsc{FindRow}(i, k)$ \Comment{\stepr{2} delta-map row}
 \If{$r \neq \bot$}
 \If{$c < r.\mathit{vf}$} \Comment{ring too short}
 \If{$r$'s pinned LSN $\ell_p$ covers $c$} \State \Return $H(k, \ell_p, e.\mathit{id})$ \EndIf
 \State \Return \textsc{Unknown}
 \EndIf
 \State $\ell \gets \max\{x \in r.\mathit{ring} : x \le c\}$
 \If{$\ell$ exists} \State \Return $H(k, \ell, e.\mathit{id})$ \EndIf
 \EndIf
 \If{$e$ has no parent} \State \Return \textsc{Unknown} \EndIf
 \State $c \gets \min(c, e.\mathit{fork})$ \Comment{inherited}
 \State $w \gets e.\mathit{parent}$;\ $i \gets e.\mathit{pidx}$
\EndLoop
\end{algorithmic}
\end{algorithm}

\paragraph{Resolution algorithm.} Algorithm~\ref{alg:resolve} resolves a read of page $k$ on timeline $t$ at cut-off LSN $c$. It is part of \ubpool{} only. The baseline PageServer never derives version identities and instead locates the layers needed to reconstruct the page. For a timeline entry $e$, we write $e.\mathit{fork}$ for the fork LSN, $[e.\mathit{vf}, e.\mathit{ct}]$ for the completeness window, $e.\mathit{pidx}$ for the parent's index, and $r.\mathit{vf}$ for the lower bound of a row $r$, the oldest LSN from which its ring is complete. At each level, the walk looks for the newest write to $k$ at or below the cut-off. If it finds one, that write's LSN and the level's timeline form the version. If the timeline has no row for $k$, or wrote $k$ only after $c$, the page is inherited at $c$, and the walk ascends to the parent, lowering the cut-off to the minimum of its current value and the fork LSN. This running minimum, rather than the parent's fork LSN alone, prevents a read below a branch's own fork point from observing an ancestor's later writes. In Figure~\ref{fig:system_overview}, branch $B$ has no row for page $p$, so the walk moves to its parent $R$ with cut-off 200 (the fork LSN) and finds $R$'s write at LSN 100, which gives version $H(p, 100, R)$.

Following the safe-fallback principle (P3), the walk returns \emph{unknown} in five cases: (i)~an entry is missing or has been recycled; (ii)~the cut-off lies above a level's completeness window, so writes may not yet have been ingested; (iii)~it lies below that window but above the level's fork LSN, so history may have been pruned; (iv)~the ring no longer reaches back to the cut-off and the pinned entry does not cover it; and (v)~the walk leaves the root without finding a write.

\paragraph{Lookup cost.} Each level of the walk reads one timeline entry and one delta-map row, a few cache-line loads from UB memory, so the cost of a lookup grows linearly with the branch's depth. In our workload, where the deepest branches lie five levels below the root, a complete lookup, including the 8\,KB copy, takes about 3.9\,\textmu{}s on average (\S\ref{section:eval:perf}).

\subsection{Shared Memory}
\label{section:ub_design:shared-memory}

\paragraph{Layout.} The pool is a single segment that the PageServer allocates from UB shared memory and that every compute node maps. It holds the version manager's two tables in a reservation of 1/32 of the segment (32\,MB of a 1\,GB pool), a hash directory that maps a $\mathit{VersionId}$ to a slot, and the page slots. Each 8\,KB slot carries 80 bytes of metadata (its identity, full key, generation, state, and last-read time); all metadata together occupy about 5\% of the pool.

\paragraph{Concurrency.} Compute nodes read the segment without locks while the PageServer updates it, so the PageServer makes every update safe to observe. Each page slot has a generation counter that the PageServer increments before reusing the slot. A reader checks this counter before and after copying the page and, if it has changed, retries or falls back to the PageServer. When a full delta-map row receives a new write, the PageServer first moves its lower bound $r.\mathit{vf}$ past the oldest entry and then overwrites that entry. A concurrent reader therefore sees either a complete row or one whose lower bound lies above its cut-off, in which case it falls back to the PageServer. It never sees a row that wrongly appears to contain no write, which would make it return an ancestor's older version of the page.

\paragraph{Eviction policy.} When the pool is full, \ubpool{} evicts pages with an approximate LRU policy. A compute node that hits a slot records a coarse last-read time in the slot's metadata. Version metadata, in contrast, is reclaimed in the background. When a branch is deleted, a background task removes its delta-map rows before freeing its timeline entry, so a new branch cannot inherit a deleted branch's history. Page slots need no explicit reclamation, since a version that no branch can reach is never looked up again and is eventually evicted.

\section{Evaluation}
\label{section:eval}

We evaluate how much redundant page reconstruction agent-memory branching causes, which factors govern it, and how much of it a shared page pool removes. Section~\ref{section:eval:sharing} quantifies the redundancy in the baseline, Section~\ref{section:eval:sens} varies workload and system parameters one at a time, and Section~\ref{section:eval:perf} measures the work \ubpool{} removes and its effect on end-to-end time.

\subsection{Experimental Setup}
\label{section:eval:setup}

\paragraph{Testbed.} We run all experiments on a UB server with a HiSilicon Kunpeng~950 CPU, 1\,TB of DRAM, and openEuler 24.03 LTS SP4. The PageServer, the Safekeepers, and all compute nodes run as containers on this server. \ubpool{} uses a 1\,GB segment of the server's UB shared memory. The version manager, the slot metadata, and the directory occupy 5\% of it, and the rest holds 8\,KB pages.

\paragraph{Configuration.} Compute nodes run openGauss 7.0.0-RC3 with Neon's PageServer and Safekeepers, extended with \ubpool{}. Unless stated otherwise, each compute node has a 10\,MB local buffer and a 256\,MB LFC. Each branch starts a fresh compute node, so its local buffer and LFC start empty.

\paragraph{Workload.} We run the \branchmem{} workflow of \S\ref{sec:branchmem}. The root branch holds the LoCoMo-derived memory store of 4{,}283 memories with 384-dimensional embeddings and an HNSW index, which the root builds once during setup. The workflow then walks a tree of sessions. Each branch forks from its parent, starts a fresh compute node, ingests one session (per turn: \textsc{Search} for the $k$ nearest memories, \textsc{Strengthen}, \textsc{Update\_Neighbor}, \textsc{Insert\_Turn}), consolidates (\textsc{Read\_Touched}, \textsc{Reembed}), and answers the session's three questions (\textsc{Expand}). It is then closed and either kept as a parent for the next level or discarded. \textsc{Reembed} rewrites the vectors of the touched memories and updates the branch's inherited index in place, so no branch rebuilds the index. After each session, \branchmem{} runs a row count and an \texttt{EXPLAIN}. We report these \emph{post-session checks} separately from the \emph{benchmark phases} (ingest, consolidate, QA). The default tree has five levels with five children per parent, of which two survive, giving 155 branches. It uses $k{=}10$, and a branch ingests 13 turns on average.

\paragraph{Methodology.} Each experiment runs two arms in one invocation that differ only in \ubpool{}. In the \emph{baseline}, the pool is disabled and a local-buffer miss goes to the LFC and then to the PageServer. In the \emph{\ubpool{}} arm, a local-buffer miss probes the pool first. From the default configuration, we vary one factor at a time: the local buffer (8 to 40\,MB); the memory store (4{,}283 to 20{,}000 memories at the default 10\,MB local buffer, padded with synthetic filler rows identical in both arms); the retrieval breadth $k$ (5 to 30); the vector index (HNSW or IVFFlat); and the pool capacity (128\,MB to 1\,GB). We instrument the openGauss buffer manager to attribute every page access to its source (local-buffer hit, pool hit, LFC hit, or PageServer fetch) and time it with a monotonic nanosecond clock. We call the baseline's fetches the \emph{demand}. The \emph{absorbed share} is the fraction of the reads below the local buffer, other than LFC hits, that the pool serves; most results instead report the share of the demand that \ubpool{} removes. To attribute reads to individual page versions, we also run the default tree with tracing. The trace logs every PageServer request, every \emph{fill} (the PageServer writing a version into the pool), and every pool hit with its version and branch, and samples the pages held in each local buffer.

\subsection{Redundant Reconstruction}
\label{section:eval:sharing}

This section characterizes the redundant reconstruction in the baseline. We first identify where a branch's reads miss its local buffer, then separate the reuse that a branch's own caches absorb from the reuse across branches that reaches the PageServer.

\paragraph{Page sources.} Redundant work can arise only in PageServer fetches, as only a fetch makes the PageServer reconstruct a page. Table~\ref{tab:page_sources} summarizes the page sources in the default tree. Of the baseline's 39.4 million page accesses, the local buffer serves 98.7\%, the LFC 252{,}577, and the PageServer 231{,}471. An LFC hit re-reads a page that the compute node has already fetched or written and costs the PageServer nothing. The rest of this section analyzes the fetches.

\begin{table}[t]
\centering
\caption{\textbf{Page sources in the default tree} (155 branches, 10\,MB local buffer, 4{,}283 memories, $k{=}10$), summed over all branches in the benchmark phases.}
\label{tab:page_sources}
\footnotesize
\setlength{\tabcolsep}{2.5pt}
\begin{tabular}{lrrrrrr}
\toprule
Arm & Accesses & Buffer hits & LFC hits & Pool hits & Fetches & Absorbed \\
\midrule
Baseline & 39{,}383{,}423 & 38{,}885{,}922 & 252{,}577 & 0 & 231{,}471 & -- \\
\ubpool{} & 38{,}786{,}601 & 38{,}297{,}908 & 55{,}087 & 406{,}185 & 14{,}281 & 96.6\% \\
\bottomrule
\end{tabular}
\end{table}

\begin{figure}[t]
 \centering
 \includegraphics[width=\columnwidth]{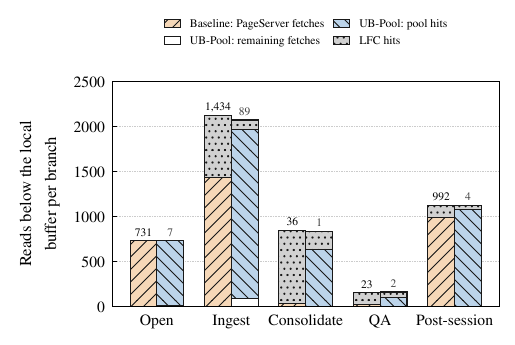}
 \caption{\textbf{Reuse over a branch's life}: reads below the local buffer per branch, by phase, in the default tree (averaged over 155 branches). For each phase, the left bar gives the baseline's PageServer fetches and LFC hits, and the right bar the \ubpool{} arm's remaining fetches, pool hits, and LFC hits; the numbers above the bars give the fetches in each arm.}
 \label{fig:phases}
\end{figure}

\paragraph{Where misses arise.} Figure~\ref{fig:phases} decomposes the reads below the local buffer of an average branch by phase. Starting the compute node incurs 731 fetches before the branch issues its first query, while its LFC is still empty. Ingest incurs the most, 1{,}434 fetches, mainly in \textsc{Search}, which traverses the vector index on a compute node whose local buffer is initially empty, and in \textsc{Update\_Neighbor}, which appends each turn to the memories returned by the search. Consolidation incurs only 36 fetches: \textsc{Reembed}, which rewrites the embeddings of the memories touched during the session, reads 821 pages per branch below the local buffer, of which 785 are re-reads that the LFC serves. QA incurs 23. The post-session row count incurs 992 fetches, as it scans the entire table. In total, an average branch issues 3{,}216 fetches to the PageServer and 1{,}765 reads to the LFC.

\paragraph{Reuse within a branch.} Table~\ref{tab:local_reuse} relates the page accesses of a branch to the number of distinct pages it touches. On average over the 155 branches, a branch performs 249{,}631 page accesses over only 2{,}004 distinct pages. The local buffer serves 98.3\% of these accesses as repeated reads, and only 0.8\% are first reads. The 4{,}147 accesses that miss the local buffer comprise the first read of each of the 2{,}004 distinct pages and 2{,}143 re-reads of pages that the 10\,MB local buffer has evicted. The pattern is the same at every level of the tree. A private local buffer captures nearly all reuse of a branch's own working set, and the LFC serves the re-reads caused by the local buffer's capacity limits; only the first read of each page reaches the PageServer in the baseline.

\begin{table}[t]
\centering
\caption{\textbf{Reuse within a branch's local buffer} (baseline, traced run of the default tree, mean per branch over all 155 branches). Distinct pages are sampled at operation boundaries and are therefore a lower bound.}
\label{tab:local_reuse}
\footnotesize
\begin{tabular}{lrr}
\toprule
Page accesses & Per branch & Share \\
\midrule
All page accesses & 249{,}631 & 100\% \\
\quad Repeated reads, local-buffer hits & 245{,}484 & 98.3\% \\
\quad Local-buffer misses & 4{,}147 & 1.7\% \\
\quad\quad First reads of a distinct page & 2{,}004 & 0.8\% \\
\quad\quad Re-reads of evicted pages & 2{,}143 & 0.9\% \\
\bottomrule
\end{tabular}
\end{table}

\begin{figure}[t]
 \centering
 \includegraphics[width=0.9\columnwidth]{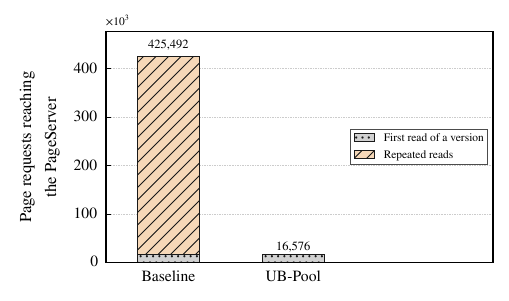}
 \caption{\textbf{PageServer requests by page identity}. Each request is either the first request for a page version or a repeated request for a version requested before.}
 \label{fig:request_identity}
\end{figure}

\paragraph{Redundancy.}  Without \ubpool{}, most of the PageServer's reconstruction work is redundant, and most of the redundancy arises across branches. In the default tree, the baseline's 425{,}492 PageServer requests ask for only 16{,}164 distinct page versions. The PageServer thus reconstructs each version 26.3 times on average and transfers 3.25\,GB to deliver 126\,MB of distinct data. Figure~\ref{fig:request_identity} classifies the requests: 96.2\% ask for a version that has already been reconstructed, and every one of them repeats a version that another branch requested first.

\subsection{Sensitivity Analysis}
\label{section:eval:sens}

We now vary one factor at a time from the default configuration. For each factor, we report how the baseline's demand changes and how much of it \ubpool{} removes.

\begin{figure}[t]
 \centering
 \includegraphics[width=\columnwidth]{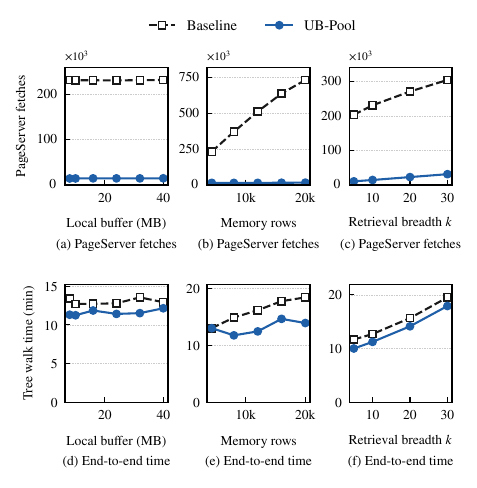}
 \caption{\textbf{Effect of memory pressure, data growth, and retrieval breadth}. Top row: PageServer fetches summed over the tree; bottom row: walk time of the whole tree. (a, d)~Local-buffer size; (b, e)~memory-store size at a 10\,MB local buffer, where memories beyond the 4{,}283 of the dataset are synthetic filler rows, identical in both arms; (c, f)~retrieval breadth $k$.}
 \label{fig:sens}
\end{figure}

\paragraph{Memory pressure.} \ubpool{} removes the same share of fetches at every local-buffer size. Figure~\ref{fig:sens}a varies the local buffer from 8 to 40\,MB. The baseline's demand stays at about 0.23 million fetches, since the LFC serves the re-reads of evicted pages and only first reads reach the PageServer. \ubpool{} leaves 14{,}266--14{,}604 fetches, removing 93.7--93.9\% at every size.

\paragraph{Data growth.} \ubpool{} removes a growing share of the demand as the memory store grows. Figure~\ref{fig:sens}b varies the store from 4{,}283 to 20{,}000 memories at a 10\,MB local buffer. With 4.7 times as many memories, the baseline's demand grows 3.2 times, from 0.23 to 0.73 million fetches, since each branch reads more pages. With \ubpool{}, the remaining fetches grow only from 14{,}425 to 15{,}583, so the share removed rises from 93.8\% to 97.9\%. Nearly all of the additional demand is for versions that the pool already holds.

\paragraph{Retrieval breadth.} \ubpool{} removes most of the demand at every retrieval breadth, although a larger $k$ leaves more fetches. A larger $k$ reads more of the index and updates more neighbours at every turn: as $k$ grows from 5 to 30 (Figure~\ref{fig:sens}c), the baseline's demand grows from 0.20 to 0.31 million fetches, and the fetches that remain with \ubpool{} grow from 10{,}349 to 31{,}167. The share of fetches removed thus falls from 94.9\% to 89.8\%, as a larger $k$ reads more distinct versions and the first read of each still reaches the PageServer. Evidence recall rises from 0.31 to 0.55 with $k$.

\begin{figure}[t]
 \centering
 \includegraphics[width=\columnwidth]{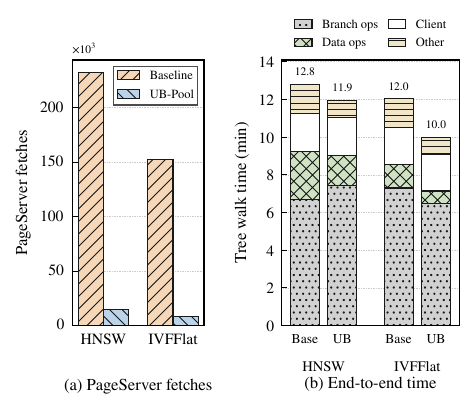}
 \caption{\textbf{HNSW and IVFFlat} (155 branches, 10\,MB local buffer, 4{,}283 memories, $k{=}10$). (a)~PageServer fetches summed over the tree. (b)~Walk time of the whole tree.}
 \label{fig:index}
\end{figure}

\paragraph{Index type.} \ubpool{} removes a similar share of fetches with either index, and the index that reads fewer pages barely shortens the walk. Figure~\ref{fig:index} compares HNSW with IVFFlat, an inverted-list index whose searches scan a few posting lists. IVFFlat reads far fewer pages: in the same run, its baseline demand is 152{,}662 fetches for 9{,}921 distinct versions, against 232{,}259 fetches for 16{,}350 versions with HNSW. \ubpool{} removes 94.7\% of IVFFlat's fetches and 93.7\% of HNSW's, and evidence recall is similar (0.31--0.37 across runs for IVFFlat, 0.32--0.34 for HNSW). Yet a third fewer fetches shortens the baseline's walk only from 12.8 to 12.0\,min (Figure~\ref{fig:index}b). IVFFlat halves the time a branch spends in database statements, from 0.97 to 0.48\,s. The rest of a branch, 4.0\,s with HNSW and 4.2\,s with IVFFlat, is work that the index does not affect: creating the branch, starting, connecting to, and closing its compute node, embedding on the client, and deleting the branch. A branch therefore takes 4.7\,s with IVFFlat against 5.0\,s with HNSW, and the walk is only 6\% shorter.

\begin{figure}[t]
 \centering
 \includegraphics[width=\columnwidth]{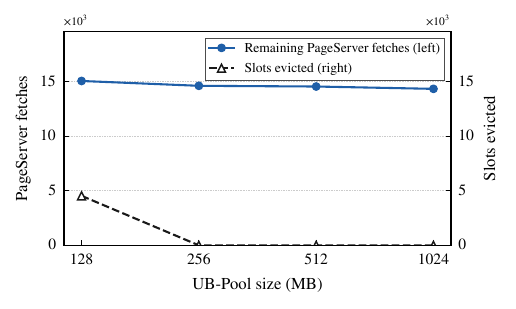}
 \caption{\textbf{Effect of the pool capacity} in the default tree, with 5\% of each pool used for metadata: PageServer fetches that remain with \ubpool{} (left axis) and slots evicted (right axis).}
 \label{fig:pool_size}
\end{figure}

\paragraph{Pool capacity.} A \ubpool{} smaller than the set of versions the tree reads keeps nearly all of the benefit, as most evicted versions are never requested again. Figure~\ref{fig:pool_size} shrinks the pool from 1\,GB to 128\,MB in the default tree. At 1\,GB, the tree occupies 19{,}187 of the 124{,}305 slots, and nothing is evicted down to 256\,MB. At 128\,MB, the pool evicts 4{,}537 slots, yet the remaining fetches rise by only 5.0\%, from 14{,}345 to 15{,}067, and the share removed stays between 93.5\% and 93.8\%. The evictions cause only about 790 additional fills, so roughly 83\% of the evicted versions are never requested again.

\subsection{Effectiveness of \ubpool{}}
\label{section:eval:perf}

We first compare the cost of a \ubpool{} hit with that of the PageServer fetch it replaces, and then measure how many fetches \ubpool{} removes, where its hits come from, and finally how the savings change operation latency and end-to-end time.

\paragraph{Per-tier access cost.} A \ubpool{} hit is within 1\,$\mu$s of an LFC hit and about 60 times faster than the PageServer fetch it replaces. In the default tree, a page read takes on average about 237\,$\mu$s from the PageServer, 3.9\,$\mu$s from \ubpool{}, and 3.6\,$\mu$s from the LFC. As \ubpool{} turns nearly all fetches into pool hits, the total time that branches wait for pages below the local buffer falls from 100.9\,s to 8.6\,s ($-$91\%). About 6.0\,s of the remaining wait is spent on the fetches that still reach the PageServer.

\paragraph{Reconstruction and data movement.} \ubpool{} makes the PageServer reconstruct each page version about once for the whole tree, instead of once for every branch that reads it. In the default tree, it removes 93.8\% of the fetches and cuts the page payload transferred from 1.77\,GB to 112\,MB. Branches issue about as many reads below the local buffer in both arms (Table~\ref{tab:page_sources}), and the pool serves most of those that reach the PageServer in the baseline. It also serves 197{,}490 re-reads that the LFC serves in the baseline, which is why its hits exceed the fetches it removes. These extra hits replace local reads of similar cost and save no work. The fetches that remain are close to the minimum. Of these requests, 16{,}228 of the 16{,}576 requests that still reach the PageServer are the first read of a version (Figure~\ref{fig:request_identity}), which must be reconstructed once before any branch can share it. The reduction holds in every configuration we vary, where \ubpool{} removes 89.8--97.9\% of the fetches (Figures~\ref{fig:sens} and~\ref{fig:index}).

\begin{figure}[t]
 \centering
 \includegraphics[width=\columnwidth]{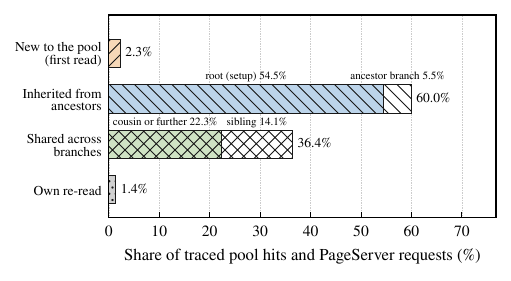}
  \caption{\textbf{Origin of pool hits} (\ubpool{}, levels 2--5). Pool hits and PageServer requests, by what first brought the page version into the pool.}
 \label{fig:pool_provenance}
\end{figure}

\paragraph{Origin of pool hits.} Nearly all pool hits are on versions that another branch, or the setup before the walk, brought into the pool. Figure~\ref{fig:pool_provenance} attributes each of the 711{,}253 pool hits and PageServer requests that the 150 branches of levels 2 to 5 issue to whatever first brought its version into the pool. We leave out the first level, whose branches have no ancestor branch or cousins. Only 2.3\% of these reads find their version absent and make the PageServer reconstruct and fill it. The other 97.7\% hit a version already in the pool. Ancestors brought in the version for 60.0\% of the reads: 54.5\% by the root's setup before the walk, which loaded the memory store and read the system catalogs that every branch inherits, and 5.5\% by an ancestor branch. Branches outside the reader's own line brought in a further 36.4\%, 14.1\% by a sibling and 22.3\% by a cousin or a more distant branch. Such branches share an ancestor and read the same inherited versions, so whichever runs first brings each version in for the others. Only 1.4\% of the reads return to a version that the reader itself brought in and later evicted. A branch's own caches already capture its reuse of its own pages. \ubpool{} adds the reuse across branches, so an inherited version is reconstructed once and every later reader pays only a load from UB memory.

\begin{figure}[t]
 \centering
 \includegraphics[width=0.85\columnwidth]{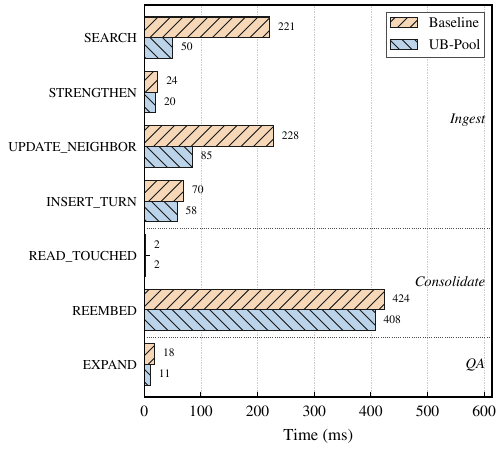}
 \caption{\textbf{Time per operation}: mean time per branch spent in each operation of the ingest, consolidate, and QA phases, summed over all calls of the operation in the branch.}
 \label{fig:phase_time}
\end{figure}

\paragraph{Phase latency.} The operations that read inherited data on a cold compute node gain the most. Figure~\ref{fig:phase_time} shows the time each database operation takes per branch. \textsc{Search} is dominated by fetches, 741 per branch in the baseline. With \ubpool{}, most misses of the first \textsc{Search} become pool hits, so its median time falls from 129.6 to 10.2\,ms, that of a later \textsc{Search} from 4.1 to 1.5\,ms, and the total \textsc{Search} time per branch from 221 to 50\,ms. \textsc{Update\_Neighbor}, which rewrites up to $k$ neighbours at each turn, issues 639 fetches per branch and falls from 228 to 85\,ms, and \textsc{Expand} in QA falls from 18 to 11\,ms. Operations dominated by writes or computation change less. \textsc{Strengthen} fetches few pages and changes by only 16\%. \textsc{Reembed}, the most expensive operation, updates the HNSW graph in place on buffered pages: the local buffer serves 99.5\% of its accesses, and the LFC most of the rest. It falls only from 424 to 408\,ms. Over the benchmark phases, the time a branch spends in database statements falls from 0.99 to 0.63\,s ($-$36\%).

\paragraph{End-to-end time.} \ubpool{} shortens the walk of the default tree from 12.7 to 11.2\,min ($-$12\%). Most of the saving is in database operations, which take 2.5\,min in the baseline and 1.6\,min with \ubpool{}. Branch management, a fixed cost per branch, takes about 6.6\,min and client-side embedding 2.0\,min in both arms. The saving grows with the store (Figure~\ref{fig:sens}e). From 4{,}283 to 20{,}000 memories, the baseline's walk grows from 13.0 to 18.4\,min, while the walk with \ubpool{} stays between 11.7 and 14.6\,min and is 24\% shorter at 20{,}000 memories (19\% between the median rounds). With a larger $k$, the walk is 8--14\% shorter (Figure~\ref{fig:sens}f), as most of the time that $k$ adds is client-side embedding and database work on buffered pages. With IVFFlat, the walk is 17\% shorter (Figure~\ref{fig:index}b).

\paragraph{Branch lifecycle and comparison with a hosted service.} Starting the compute node dominates branch management, and hosted-service latencies cover different work from ours. Per branch, the fork takes 3.9\,ms, starting the compute node 1.8\,s, connecting 11\,ms, closing the compute node 0.7\,s, and deleting the branch 30\,ms. BranchBench~\cite{ang2026branchbench} reports median latencies on Neon's hosted service of 151--177\,ms to create a branch, 417--1{,}157\,ms to connect to it, and 126--134\,ms to delete it, in its reduced configuration that excludes a workflow with 1{,}000 concurrent workers. Our fork is a single call to a PageServer on the same host. A hosted create instead passes through the service's control plane over the network and also requests a compute node, which the service starts in the background, so the subsequent connect waits only for the rest of that start. Our compute start, in contrast, launches a fresh openGauss container. With faster compute starts, the same page-wait savings would make up a larger fraction of the walk.

In the baseline, agent-memory branching makes the PageServer reconstruct each page version 26 times on average over the 155 branches of the default tree, and 96\% of its requests repeat a reconstruction already performed for another branch (\S\ref{section:eval:sharing}). Redundant fetches grow with the memory store and with retrieval breadth, yet a shared pool removes 89.8--97.9\% of the fetches in every configuration, even when the pool is smaller than the set of versions the tree reads (\S\ref{section:eval:sens}). In the default tree, \ubpool{} removes 93.8\% of the PageServer's fetches at about 4\,$\mu$s per hit, about 60 times less than the fetch it replaces. It shortens the walk by 12\%, and by up to 24\% with a larger memory store (\S\ref{section:eval:perf}).

\section{Future Work}
\label{sec:future}

\paragraph{Backing agent memory systems with a branching database.}
We plan to port existing agent memory systems~\cite{packer2023memgpt,chhikara2025mem0,rasmussen2025zep,xu2025amem} to store their memories in openGauss with Neon-style branching and \ubpool{}. This will show how different memory designs shape cross-branch page reuse, and how much \ubpool{} speeds up their retrieval and update paths.

\paragraph{Forking database state during agent exploration.}
We also plan to build agents that keep their working state in the database and fork it as they explore alternatives, for example during tree search over plans or speculative tool use. Each alternative runs on its own branch, and the agent commits the branch it selects and discards the rest. Running such agents on real tasks will let us record the branch trees and access patterns they actually produce, extend \branchmem{} with these traces, and measure end-to-end task latency and cost with and without \ubpool{}.

\paragraph{Branch-aware pool management.}
The branch tree reveals which page versions are likely to be shared, since versions created near the root are inherited by many descendants. We plan to use this structure to guide admission, eviction, and prefetching in \ubpool{}, for example by warming the pool with a parent's hot versions when a child branch is created.

\section{Related Work}
\label{sec:related}

\paragraph{Disaggregated cloud databases.}
Aurora, Socrates, and Taurus~\cite{verbitski2017aurora,antonopoulos2019socrates,depoutovitch2020taurus} separate compute from storage and move log replay into the storage tier, so that compute nodes ship log records rather than pages. Neon follows this design: its PageServer materializes any page at any LSN on demand~\cite{neonpageserver}. Compute nodes in these systems cache pages locally. This works well when a long-lived node serves one database. As we show, it fails when each short-lived branch starts on a cold node.

\paragraph{Shared and disaggregated memory for databases.}
Another line of work inserts a memory tier between compute and storage. LegoBase and PolarDB Serverless~\cite{zhang2021legobase,cao2021polardbserverless} place the buffer pool in remote memory accessed over RDMA, and Wang et al.~\cite{wang2022dsm} make the case for distributed shared-memory databases built on such a tier. PolarDB-MP and GaussDB~\cite{yang2024polardbmp,li2024gaussdb} use disaggregated shared memory for global buffer and lock management in multi-primary clusters. PolarCXLMem~\cite{yang2025cxl} brings this approach to a CXL memory pool that compute nodes access with load/store instructions. These systems share the \emph{current} version of each page among nodes that serve a single database, so they must keep cached pages coherent as pages are updated. \ubpool{} instead caches immutable historical page versions that are shared across branches. Because a version is named by the write that created it, it never changes after reconstruction, and any branch that inherits it can read the cached copy without coordination. UB~\cite{huawei_unifiedbus} provides the load/store access to remote memory that makes such a pool practical.

\paragraph{Prefix sharing in LLM serving.}
LLM inference engines face a similar redundancy at the model level. vLLM~\cite{kwon2023vllm} shares KV-cache blocks among sequences forked from a common prompt. SGLang's RadixAttention~\cite{zheng2024sglang} indexes cached KV entries by token prefix, so that branches of a tree search reuse their common history. \ubpool{} applies the same principle to database state: branches that share history should also share the work of materializing it.
\section{Conclusion}

Database branching lets an LLM agent evolve its memory along several alternative paths, with sibling sessions sharing their parent's history while their states diverge. We introduced \branchmem{}, a branching workload derived from agent memory that captures this pattern. Running \branchmem{} on openGauss with Neon, we showed that branching defeats per-compute caching. Every branch starts on a fresh compute node whose local buffer and LFC are empty, so the PageServer, the storage server that reconstructs pages on demand, rebuilds each inherited page version for every branch that reads it. In the default tree of 155 branches, the PageServer reconstructs each page version 26 times on average, and 96\% of its requests repeat an earlier reconstruction, each for a version that another branch requested first. These redundant fetches grow with the size of the memory store and with retrieval breadth.

To remove this redundancy, we designed \ubpool{}, a pool of reconstructed page versions in UB shared memory that the PageServer fills and every compute node reads directly. \ubpool{} names a page version by the write that created it, not by the branch that requests it. Sibling branches that inherit a version thus find the same slot without coordinating, and only the first request pays for its reconstruction. In the default tree, \ubpool{} removes 93.8\% of the PageServer's fetches and cuts the page payload transferred from 1.77\,GB to 112\,MB. A pool hit takes about 4\,$\mu$s instead of about 237\,$\mu$s for a fetch. \ubpool{} shortens the walk of the whole tree by 12\%, and by 24\% with 20{,}000 memories in the store. For branching agent memory, cheap branch creation is not enough. Branches must also be cheap to read, and a shared pool of page versions makes them so.



\bibliographystyle{ACM-Reference-Format}
\bibliography{sample}

\end{document}